\documentclass[letterpaper]{article} 
\usepackage[preprint]{aaai2027}  
\usepackage[hyphens]{url}  
\usepackage{graphicx} 
\usepackage{natbib}  
\usepackage{caption} 
\usepackage{booktabs}

\newcommand{\recipe}{fusion recipe}

\title{Query-Aware Truncation and Evidence Recall for Long Inputs}
\author{
    Engin Deniz Dogu, Adarsh Vatsa, William Eiers
}
\affiliations{
    School of Computing\\
    Stevens Institute of Technology\\
    Hoboken, NJ, USA\\
    edogu@stevens.edu, avatsa@stevens.edu, weiers@stevens.edu
}

\begin{document}

\maketitle

\begin{abstract}
When a long input exceeds a model's context window, an overflow policy must decide which text to remove. Long-context evaluations commonly cut out the middle of the prompt, keeping text by position alone. They do not report the cut's evidence recall: how often the kept text still holds the evidence. Their scores thus measure the cut as well as the model. Studies that compare truncation with retrieval usually use inputs the model cannot read whole, so they cannot show what truncation loses. We measure that loss and how much of it query-aware truncation recovers at the same budget by keeping the chunks that best match the question, in their original order. We test policies on AA-LCR, MRCR v2 and LongBench-v2 at windows of 32K to 262K tokens and on inputs of up to 1.06M tokens with Qwen3.6-35B-A3B and DeepSeek-V4-Flash. A query-aware configuration fixed before any reported run, the fusion recipe, recovers most of what middle truncation loses: its gain is significant at every window on AA-LCR and MRCR, but not on LongBench-v2, where truncation loses little. Ranking the same chunks without the question recovers less, although on AA-LCR the recipe's chunking and packing also help on their own. On MRCR, whose evidence we can locate, the recipe matches a prompt built around the passage to be reproduced whenever it keeps that passage, so its shortfall is one of evidence recall, not of reading. With thinking and with the second model, the gain stays significant on MRCR at every window we run them on (32K--128K) and on AA-LCR at 32K. Middle truncation also distorts comparisons: in an exploratory comparison, thinking adds less under middle truncation than under the recipe at 12 of 18 pairs of model and window, and on MRCR at 64K, it changes middle truncation's score by at most 2 points for either model but raises the recipe's by 9 and 15. Evaluations that truncate should therefore report their overflow policy and, where possible, its evidence recall.
\end{abstract}


\section{Introduction}
A language model's input often exceeds its context window: long-context benchmarks include inputs of up to a million tokens, a retrieval-augmented system can gather more evidence than fits, and an agent's history of turns and tool outputs keeps growing \cite{packer2023memgpt}. An \emph{overflow policy} must then decide which text to remove. Long-context evaluations commonly cut out the middle of the prompt \cite{bai2024longbench,bai2025longbenchv2,zhang2024infinitebench,huang2026atlas}, which often drops the answer, so their scores measure the overflow policy as well as the model. \citet{arjmandi2026distractor} shows this by comparing middle truncation with a policy that keeps only the text the benchmark's structure identifies as relevant, but real documents have no such structure. In retrieval terms, middle truncation is a retriever that keeps text by position alone while ignoring the question, and these evaluations do not report its \emph{evidence recall}: how often the kept text still holds the evidence. Even modest overflow can be costly. On AA-LCR at an 80K window, middle truncation keeps 74\% of each prompt on average, yet scores 20 points below full context.

Retrieval offers another policy. Rank chunks of the documents against the question and keep the best that fit in their original order. We call this policy \emph{query-aware truncation}. It applies order-preserving retrieval to the overflow problem, as in OP-RAG and DOS RAG \cite{yu2024oprag,laitenberger2025dosrag}. It shortens the original prompt, as truncation does, but uses the question to choose what to keep. When retrieval is compared with truncation, as in LongBench-v2 \cite{bai2025longbenchv2}, many inputs exceed the model's window, so no full-context reference shows what truncation loses. It is therefore unclear how much of truncation's loss a query-aware policy recovers at the same budget, how much of that gain comes from the question itself, and why the policy falls short when it does. Without these answers, one cannot tell how much of a truncated evaluation's score, or of a difference between two such scores, reflects the model. We answer them with a controlled evaluation in which any two policies at the same window differ only in the source text the model sees. Our contributions are:
\begin{itemize}
\item We compare overflow policies at the same token budget on three benchmarks, AA-LCR, MRCR v2 and LongBench-v2, at context windows of 32K to 262K tokens and on inputs of up to 1.06M tokens. We compare query-aware with middle truncation at three windows per benchmark with two open-weight models, Qwen3.6-35B-A3B and the larger DeepSeek-V4-Flash, each with thinking disabled and enabled.
\item As the query-aware policy, we fix a configuration of chunking, ranking and packing, the \recipe{}, before any reported run. At the same budget, it recovers most of what middle truncation loses on AA-LCR and MRCR. With thinking and with the second model, its gain stays significant on MRCR at every window we run them on (32K--128K) and on AA-LCR at 32K. In an exploratory comparison, swapping in BM25 ranking, which needs no embedding model, scores higher at 7 of 10 windows but lower on AA-LCR at 32K and 64K; neither ranking dominates.
\item We add controls that rank the same chunks without the question. They show that ranking by the question recovers more than ranking that ignores it, although on AA-LCR the recipe's chunking and packing also help on their own.
\item On MRCR, whose evidence we can locate, we split exact match into evidence recall at the token budget and exact match given the evidence, and compare with an oracle, a ranking that always keeps the passage to be reproduced. The recipe falls short of the oracle only where its prompt drops part of that passage.
\end{itemize}
We share our code, prompts and outputs \cite{dogu2026code}.

\section{Related Work}
\paragraph{Retrieval and long context.} Retrieval helps models with short and long windows alike \cite{xu2024retrieval}; full context scores higher on average but costs more, which motivates routing each query to one or the other \cite{li2024selfroute}; and adding retrieved passages helps at first, then hurts \cite{jin2025longcontext}. Choosing the parts of a document that match a query predates these systems. Passage retrieval ranks documents by their best passages \cite{callan1994passage,kaszkiel1997passage}, and query-biased summaries show a reader the sentences that match the query \cite{tombros1998query}.

\paragraph{Order-preserving retrieval.} Keeping retrieved chunks in their source order beats ordering them by score \cite{yu2024oprag,laitenberger2025dosrag} and can score above the model's full 128K window with fewer tokens \cite{yu2024oprag,bai2025longbenchv2}. LongBench-v2 already sets order-preserving retrieval against its middle-truncated full input \cite{bai2025longbenchv2}, and OP-RAG and DOS RAG compare it with long-context reading and other retrieval pipelines \cite{yu2024oprag,laitenberger2025dosrag}. We add controls that ignore the question at the same budget, an oracle, windows of 32K to 262K, and two more benchmarks, one over separate documents and one that asks for a passage reproduced exactly.

\paragraph{Truncation in long-context evaluation.} Middle truncation is the protocol of LongBench, LongBench-v2 and $\infty$Bench \cite{bai2024longbench,bai2025longbenchv2,zhang2024infinitebench} and of a recent harness that includes AA-LCR, LongBench-v2 and another version of MRCR \cite{huang2026atlas}; HELMET instead cuts long documents from the end \cite{yen2025helmet}, and RULER generates each input at the length it tests \cite{hsieh2024ruler}. Middle truncation removes the part of a long input that models use least well \cite{liu2024lost}, yet \citet{arjmandi2026distractor} shows that it confounds studies of context length, with closed models on inputs of up to about 180K tokens. Their alternative is much like our oracle on MRCR, and we test two open-weight models, with thinking disabled and enabled, on inputs of up to 1.06M tokens. Our evidence-recall analysis applies the answer-in-context diagnostic of \citet{bala2026recall}, which asks whether the answer survives packing, to context windows of 32K to 262K tokens rather than budgets of 96 to 224 tokens.

\paragraph{Other ways to fit the window.} Prompt compression and context pruning drop tokens or sentences with a model that reads the question \cite{jiang2024longllmlingua,chirkova2025provence}. Other methods select context inside the model from a memory of earlier blocks or from the key-value cache \cite{xiao2024infllm,li2024snapkv}. Agentic methods instead read the input over several model calls, recursing over the prompt \cite{zhang2025rlm} or searching it with file tools \cite{belcak2026longcontext}. We keep one model call and standard retrieval rankers.

\section{Benchmarks}
We choose three benchmarks whose answers come from a long input in different ways: reasoning across several documents (AA-LCR), reproducing one passage of a long conversation, which tests conversation memory (MRCR v2), and answering a question about one long text (LongBench-v2; Table~\ref{tab:benchmarks}). The served model reads up to 262K tokens, which holds every AA-LCR and LongBench-v2 prompt we keep. We therefore impose a 64K context window on these two benchmarks so that every prompt overflows and use the 262K run of the same prompt as the full-context reference. On MRCR, we use the model's full 262K window, which three of its four conversations exceed, so only the shortest has a full-context reference. We call 64K on AA-LCR and LongBench-v2, and 262K on MRCR, each benchmark's \emph{default window}.

\begin{table*}[t]
\centering
\small
\begin{tabular}{lrlrrrl}
\toprule
Benchmark & Questions & Sources & Default Window & Prompt Tokens & Kept & Scoring \\
\midrule
AA-LCR & 100 & 30 document sets & 64K & 88K--122K & 58\% & LLM judge \\
MRCR v2 & 120 & 4 conversations & 262K & 133K--1.06M & 67\% & Exact match \\
LongBench-v2 & 221 & 194 texts & 64K & 66K--259K & 54\% & Answer letter \\
\bottomrule
\end{tabular}

\caption{The three benchmarks in our experiments. Kept is the mean share of a prompt that middle truncation keeps at the default window. Window sizes are exact: 32K, 64K, 80K, 128K and 262K are 32,768, 65,536, 81,920, 131,072 and 262,144 tokens.}
\label{tab:benchmarks}
\end{table*}

\paragraph{AA-LCR.} Artificial Analysis Long Context Reasoning \cite{artificialanalysis2025aalcr} asks questions over sets of 2 to 24 documents (median 6) that are mostly company documents. Answering can require combining facts across documents and computing a result. An LLM judge grades the free-text answers (see Experiments).

\paragraph{MRCR v2.} Multi-round coreference resolution (MRCR) \cite{vodrahalli2024michelangelo} hides four identical requests for a piece of writing in a long synthetic conversation, each answered differently. The model must reproduce one of the four responses, the target, after a given random string. We use the four-needle files of Google DeepMind's MRCR v2 release \cite{deepmind2026mrcrv2}, with conversations of 133K, 267K, 533K and 1.06M tokens, and take 30 evenly spaced questions from each. It is the only one of our benchmarks whose evidence we can locate, which makes an oracle and evidence recall possible. We count an answer as correct only if it is the random string followed by the target response exactly, whereas the benchmark's released score gives partial credit by string similarity (see the appendix).

\paragraph{LongBench-v2.} LongBench-v2 \cite{bai2025longbenchv2} has 503 four-choice questions over long texts in six categories. We keep the 221 whose full prompt overflows the 64K window but fits the model's 262K, so that each has a full-context reference. The model answers with a single letter, so scoring is exact.

\section{Methodology}
Our goal is a comparison in which any two policies at the same window differ only in the source text the model sees. All policies therefore share one pipeline, and we build the selection policies from three interchangeable stages (chunking, ranking and packing; appendix Figure~\ref{fig:pipeline}) so that a control can change one stage and keep the others. On MRCR, an oracle and a measure of evidence recall separate a ranking that misses the evidence from a model that fails to use it.

\paragraph{Budget and truncation.} A prompt holds fixed instructions, one or more source documents and a question. At each window, the input budget is the window minus the tokens reserved for the answer, and we count a prompt's tokens on the fully rendered request, with the served model's tokenizer and chat template. We send the prompt unchanged if it fits. If it is longer, every overflow policy keeps the instructions and the question whole. \emph{Middle truncation}, the baseline, keeps equal numbers of tokens from the start and the end of the request's last message and silently drops the middle; the appendix reports two variants that mark the cut or keep only the start. \emph{Selection} instead rebuilds the request from a subset of its source text. Query-aware truncation is selection with a ranking that uses the question, and our controls are selection with a ranking that ignores it. Table~\ref{tab:policies} lists the policies; within each of its groups, the selection policies share chunking and packing and differ only in their ranking.

\begin{table}[t]
\centering
\small
\setlength{\tabcolsep}{3pt}
\begin{tabular}{lccccc}
\toprule
Policy & Question & Chunks & Neighbors & Fill & Floor \\
\midrule
Middle truncation & no & --- & --- & --- & --- \\
\addlinespace
Random chunks & no & 7,500 & no & no & no \\
Position & no & 7,500 & no & no & no \\
BM25 & yes & 7,500 & no & no & no \\
\addlinespace
Position recipe & no & 1,024 & yes & yes & yes \\
BM25 recipe & yes & 1,024 & yes & yes & yes \\
Fusion recipe & yes & 1,024 & yes & yes & yes \\
Oracle & target & 1,024 & yes & yes & yes \\
\addlinespace
Full context & --- & --- & --- & --- & --- \\
\bottomrule
\end{tabular}

\caption{The policies in the main text. Question: whether the choice of text uses the question; the oracle ranks the target turn first. Chunks: tokens per chunk; the default is 7,500 and 3,500 on MRCR. Neighbors, Fill and Floor are steps (2) to (4) of the \recipe. Dashes: not applicable, as middle truncation and full context do not chunk the prompt.}
\label{tab:policies}
\end{table}

\paragraph{Chunking.} We split each document into overlapping chunks, measured with the embedding model's tokenizer. Unless stated otherwise, chunks are 7,500 tokens with 750 of overlap, safely below our 8,192-token cap on embedding input, and 3,500 with 350 on MRCR.

\begin{figure}[t]
\centering
\includegraphics[width=\columnwidth]{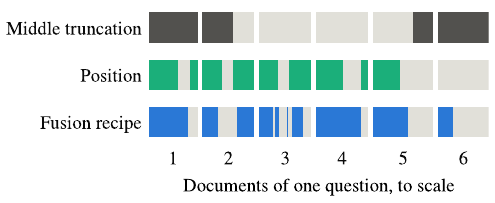}
\caption{The text of one AA-LCR question's six documents (the median number) that three policies keep at the 64K window, to scale; light gray text is dropped. Middle truncation loses documents 3 and 4. Position takes the first and last chunk of each document in turn and runs out of budget in document 5, so document 6 keeps nothing. The \recipe{} keeps text from every document, chosen by the question.}
\label{fig:spans}
\end{figure}

\paragraph{Ranking.} A ranking orders all chunks of a prompt. Three rankings use the question: BM25 ($k_1 = 1.2$, $b = 0.75$, on lower-cased words) \cite{robertson2009bm25}; dense, by cosine similarity between Qwen3-Embedding-0.6B embeddings of each chunk and of an instruction-prefixed query \cite{zhang2025qwen3embedding}; and fusion, by reciprocal-rank fusion ($k = 60$) of the two \cite{cormack2009rrf}. We query with the question on AA-LCR, and with the question and its four choices on LongBench-v2. On MRCR, we query with the description of the requested item (its format, topic and style), which a fixed pattern extracts from the question. \emph{Position} applies middle truncation to each document rather than to the whole prompt. It ranks each chunk by its distance in chunks from the nearer end of its document, breaking ties by document order (Figure~\ref{fig:spans}). \emph{Random} shuffles the chunks with a fixed seed per question. Neither uses the question, so comparing these controls with the rankings that do shows what ranking by the question adds.

\paragraph{Packing and rendering.} We add chunks in rank order for as long as the re-rendered prompt fits the budget. We then merge overlapping chunks and return the kept text to the original prompt template in its original order, with an omission marker wherever text is dropped inside a document. All selection policies, including the controls and the oracle, render the kept text this way. On AA-LCR, a document with nothing kept is left out (Figure~\ref{fig:spans}). Packing stops at the first chunk that does not fit by default. This means that selection sends fewer tokens than truncation at the same budget: under 1\% fewer at MRCR's 262K window, 3--6\% at 64K and 7--15\% at 32K.

\paragraph{The \recipe.} The \recipe{} is the query-aware configuration in our primary comparisons. It ranks by fusion, the reciprocal-rank fusion of the BM25 and dense rankings, and adds four steps to the default chunking and packing, each aimed at a weakness of the defaults: (1) chunks of 1,024 tokens with 128 of overlap, for finer selection; (2) each ranked chunk widened by one neighboring chunk on each side, so that a small chunk keeps its context; (3) \emph{fill packing}, which uses the budget that default packing leaves unused by adding lower-ranked chunks that still fit and then trimming the best remaining chunk to the leftover budget; and (4) a \emph{document floor}, which favors keeping text from every document by placing the best chunk of each before any document's second chunk. We add the floor after a pilot on AA-LCR in which dense retrieval leaves at least one document out for 63 of 100 questions. We fix these steps in a plan written before any run reported here, with a cumulative ablation that adds them to fusion one at a time on MRCR and LongBench-v2 (Table~\ref{tab:ladder}, in the appendix) and the rule that the ablation's last configuration becomes the recipe. The \emph{position recipe} and \emph{BM25 recipe} take the same four steps but rank by position or BM25 to separate the effect of the recipe's ranking from that of its steps.

\paragraph{Oracle.} On MRCR, the oracle first ranks the chunks that overlap the target turn, then those that overlap the other needle turns, then the rest in the \recipe's order. Its chunks, packing and prompt format are the recipe's, so it shows what the recipe achieves when its prompt always keeps the target turn complete.

\paragraph{Evidence recall.} We record which source text each prompt keeps. On MRCR, the only benchmark whose evidence we can locate, we can also tell whether each prompt holds the complete target turn and all needle turns. A turn missing any of its text is incomplete. We then split exact match into a retrieval factor, \emph{evidence recall} at the token budget (the share of prompts that hold the complete target turn), and a reading factor, exact match on those prompts (Table~\ref{tab:visibility}).

\section{Experiments}
We design the experiments around four research questions:
\begin{description}
\item[RQ1:] At the same token budget, how much of what middle truncation loses does query-aware truncation recover?
\item[RQ2:] How much of the difference between query-aware and middle truncation comes from ranking by the question, rather than from how the text is chunked and packed?
\item[RQ3:] Where query-aware truncation falls short, is the evidence missing from the prompt, or does the model fail to use it?
\item[RQ4:] Does the difference between query-aware and middle truncation change with thinking or a second model?
\end{description}

\paragraph{Models and setup.} Our main model is Qwen3.6-35B-A3B \cite{qwen2026qwen36}, an open-weight mixture-of-experts model with a 262K-token context window which we serve with vLLM 0.19.1 \cite{kwon2023vllm} on four NVIDIA L40S GPUs, one request at a time. We run it with greedy decoding and thinking disabled, so that each run is repeatable. For RQ4, we add three configurations: Qwen3.6 with thinking enabled, and DeepSeek-V4-Flash \cite{deepseek2026v4}, a mixture-of-experts model with 284B parameters (13B active) and a 1M-token window, with thinking disabled and with thinking at its high reasoning effort. We count each model's budgets in its own tokens. A thinking run sends the same prompts as the run without thinking, with an allowance of 81,920 tokens for reasoning and answer on top of the prompt, or less where the model's own window runs out first. If reasoning uses up the allowance, the answer is empty and counts as wrong, as happens for 46 of Qwen3.6's 221 full-context prompts on LongBench-v2. Both models sample their answers with thinking enabled, and DeepSeek's greedy answers also vary between runs, so each run in these configurations is one sample. We repeat AA-LCR's middle truncation and recipe at 64K three times to measure the spread. The appendix gives the serving, sampling and prompt details.

\paragraph{Conditions.} All four configurations run the same 29 conditions, including middle truncation and the \recipe{} at three windows per benchmark. Qwen3.6 without thinking also runs the other policies, more windows and the ablation. The appendix lists every condition. Unless stated otherwise, results are at each benchmark's default window (Table~\ref{tab:benchmarks}).

\begin{table*}[t]
\centering
\small
\begin{tabular}{l rl rl rl}
\toprule
 & \multicolumn{2}{c}{AA-LCR, 64K} & \multicolumn{2}{c}{MRCR v2, 262K} & \multicolumn{2}{c}{LongBench-v2, 64K} \\
\cmidrule(lr){2-3} \cmidrule(lr){4-5} \cmidrule(lr){6-7}
Policy & Acc. & $\Delta$ [95\% CI] & EM & $\Delta$ [95\% CI] & Acc. & $\Delta$ [95\% CI] \\
\midrule
Middle truncation & 40.0 &  & 38.3 &  & 40.7 &  \\
\midrule
Random chunks & 35.0 & $-$5.0 [$-$15.7, +6.0] & 41.7 & +3.3 [$-$4.2, +10.8] & 41.2 & +0.5 [$-$6.1, +6.9] \\
Position & 46.0 & +6.0 [$-$4.6, +16.5] & 38.3 & 0.0 [$-$2.5, +2.5] & 42.5 & +1.8 [$-$1.8, +5.6] \\
BM25 & 54.0 & +14.0 [+2.9, +23.9] & 60.0 & +21.7 [+13.3, +30.0] & 48.9 & +8.1 [+2.4, +14.2] \\
\midrule
Position recipe & 52.0 & +12.0 [0.0, +22.7] & --- &  & --- &  \\
BM25 recipe & 53.0 & +13.0 [+5.5, +21.9] & 57.5 & +19.2 [+10.8, +26.7] & 49.8 & +9.0 [+3.8, +14.3] \\
Fusion recipe & 64.0 & +24.0 [+14.3, +35.0] & 61.7 & +23.3 [+15.0, +30.8] & 47.1 & +6.3 [+0.9, +12.0] \\
\midrule
Full context (262K) & 65.0 & +25.0 [+15.1, +35.2] & --- &  & 46.6 & +5.9 [+0.9, +11.4] \\
Oracle & --- &  & 61.7 & +23.3 [+15.0, +30.8] & --- &  \\
\bottomrule
\end{tabular}

\caption{The policies of Table~\ref{tab:policies} at each benchmark's default window, with Qwen3.6 without thinking; Table~\ref{tab:other}, in the appendix, gives the others. Acc.\ and EM are percentages; $\Delta$ is the paired difference from middle truncation in points, with its 95\% bootstrap interval. Random chunks is the first of three seeds.}
\label{tab:main}
\end{table*}

\begin{figure*}[t]
\centering
\includegraphics[width=\textwidth]{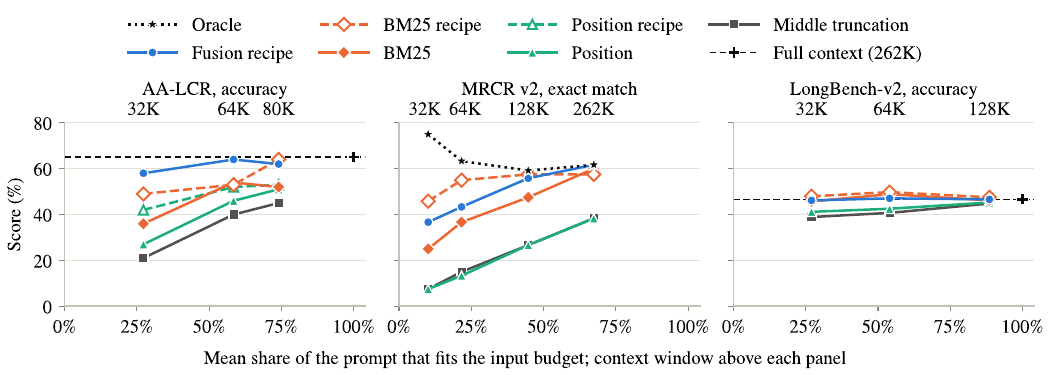}
\caption{Score against the mean share of each prompt that fits the input budget, at the windows marked above each panel, with Qwen3.6 without thinking. Dashed lines take the \recipe's steps with another ranking: the position recipe on AA-LCR, and the BM25 recipe on every benchmark. MRCR has a full-context reference only for its 133K conversation, so its panel shows the oracle instead. Table~\ref{tab:windows}, in the appendix, gives the paired intervals.}
\label{fig:policies}
\end{figure*}

\begin{table}[t]
\centering
\small
\begin{tabular}{lrrrr}
\toprule
 & \multicolumn{2}{c}{Recall} & EM given & \\
\cmidrule(lr){2-3}
Policy & target & needles & target & EM \\
\midrule
\multicolumn{5}{l}{\emph{32K window}} \\
Middle truncation & 9 & 0 & 81.8 (11) & 7.5 \\
BM25 recipe & 65 & 29 & 70.5 & 45.8 \\
Fusion recipe & 48 & 9 & 77.2 & 36.7 \\
Oracle & 100 & 100 & 75.0 & 75.0 \\
\midrule
\multicolumn{5}{l}{\emph{64K window}} \\
Middle truncation & 18 & 1 & 85.7 (21) & 15.0 \\
BM25 recipe & 86 & 65 & 64.1 & 55.0 \\
Fusion recipe & 71 & 41 & 61.2 & 43.3 \\
Oracle & 100 & 100 & 63.3 & 63.3 \\
\midrule
\multicolumn{5}{l}{\emph{128K window}} \\
Middle truncation & 42 & 22 & 64.0 & 26.7 \\
BM25 recipe & 98 & 93 & 58.5 & 57.5 \\
Fusion recipe & 89 & 77 & 62.6 & 55.8 \\
Oracle & 100 & 100 & 59.2 & 59.2 \\
\midrule
\multicolumn{5}{l}{\emph{262K window}} \\
Middle truncation & 62 & 50 & 61.3 & 38.3 \\
BM25 recipe & 100 & 100 & 57.5 & 57.5 \\
Fusion recipe & 100 & 99 & 61.7 & 61.7 \\
Oracle & 100 & 100 & 61.7 & 61.7 \\
\bottomrule
\end{tabular}

\caption{MRCR evidence recall and exact match (EM) with Qwen3.6 without thinking, 120 questions per row. Recall: the percentage of prompts that keep the target turn complete, and that keep all four needle turns complete. EM given target: EM on the prompts that keep the target turn complete, with their number when below 30. On the questions whose target turn the \recipe{} keeps complete, the oracle scores 68.4, 62.4, 58.9 and 61.7 at 32K, 64K, 128K and 262K.}
\label{tab:visibility}
\end{table}

\paragraph{Grading.} We score MRCR and LongBench-v2 deterministically and grade AA-LCR as its v1.1 release specifies \cite{artificialanalysis2025aalcr,artificialanalysis2026methodology}. An LLM judge, OpenAI's GPT-5.6 Luna at medium reasoning effort, applies the published equality checker. To check Luna, we also grade every answer with the served model and label by hand every answer on which the two graders disagree, plus a random sample of those on which they agree. We estimate Luna's accuracy at 95.3\% (95\% interval [84.9, 99.1]), and the errors we find change no run's accuracy by more than two points (Table~\ref{tab:grader}, in the appendix). Answers that reach the 4,096-token cap, 4.5\% of AA-LCR answers, are mostly graded incorrect, but they do not explain the \recipe's lead over middle truncation (see the appendix).

\paragraph{Statistics.} We run each condition once, apart from the repeats above. We report paired differences from middle truncation at the same window, with 95\% percentile intervals from 10,000 bootstrap resamples. We resample together the questions that share a source (the 30 document sets of AA-LCR and the 194 texts of LongBench-v2). MRCR has only four conversations, so we resample questions within each, and its intervals hold for these four conversations only. The plan we wrote before any reported run names two primary comparisons for RQ1 and RQ2: the \recipe{} against middle truncation, and against position, which selects text without the question. We test both at every window on every benchmark, 20 comparisons in all, with a paired randomization test, correct the 20 $p$-values with Holm's method (\citealt{holm1979multiple}; Table~\ref{tab:primary}, in the appendix), and call a difference significant only when its corrected $p$-value is below 0.05. For RQ4, a plan agreed before DeepSeek's full runs fixes ten primary comparisons for each of the four configurations, all named before any thinking run: the recipe against middle truncation at the nine windows that all four configurations run, and against position on AA-LCR at 64K, Holm-corrected within each configuration (Table~\ref{tab:extension}, in the appendix). Every other comparison is exploratory, and we report its interval without correction. Our intervals cover the sampling of questions, but not the serving stack. A third serving node, which first served 17 of our runs, answers identical prompts differently even with greedy decoding, so under a rule fixed beforehand we report only reruns of those runs on one of our two other nodes. With the third node's runs, scores move by up to 6 points, and the recipe's lead over position on AA-LCR at 64K would not be significant (see the appendix).

\section{Results}
\begin{figure}[t]
\centering
\includegraphics[width=\columnwidth]{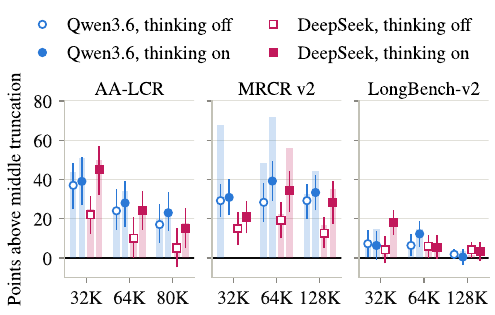}
\caption{The \recipe's lead over middle truncation (markers, with 95\% bootstrap intervals) and what middle truncation loses against full context or, on MRCR, the oracle (bars), at every window all four configurations run; only Qwen3.6 without thinking runs the oracle at 32K. Table~\ref{tab:extension}, in the appendix, gives the numbers and Holm-corrected tests.}
\label{fig:extension}
\end{figure}

RQ1 to RQ3 rest on Qwen3.6 without thinking, which runs every policy (Table~\ref{tab:main} and Figure~\ref{fig:policies}; Table~\ref{tab:windows}, in the appendix, gives every window), and RQ4 compares the four configurations (Figure~\ref{fig:extension}). Differences are in points, against middle truncation at the same window unless stated otherwise.

\paragraph{RQ1: Middle truncation costs much of the score, and query-aware truncation recovers most of it.} On AA-LCR at 64K, middle truncation scores 40\%, 25 points below full context, and the \recipe{} scores 64\%, recovering 24 of those points (Table~\ref{tab:main}). The position recipe, which takes the same steps but ignores the question, recovers 12. On MRCR at the 262K window, middle truncation scores 60\% on the 133K conversation, which fits, but only 10\% on the longest conversation of 1.06M tokens. The recipe matches the oracle on every conversation and scores 63\% on the longest (Figure~\ref{fig:mrcr-length}, in the appendix). The recipe's gain is significant at every window on both benchmarks (Table~\ref{tab:primary}). Truncating differently does not help. Marking the cut or keeping only the start of the documents moves the score by at most 2 points (Table~\ref{tab:other}, in the appendix). Much of middle truncation's loss thus comes from which text it drops and not from the shorter prompt. LongBench-v2 leaves little to recover because the model draws little from its texts. It scores 32.1\% with no context, against 25\% for random guessing, and 46.6\% with full context, so its texts are worth 14.5 points, against 64 points on AA-LCR. At 64K, middle truncation keeps just over half of each prompt on both benchmarks and loses about two fifths of what the texts are worth. That is 25 points on AA-LCR but only 5.9 on LongBench-v2, where the recipe's gain is not significant at any window.
\paragraph{RQ2: Ranking by the question helps, and on AA-LCR so do the recipe's steps.} Ignoring the question gains little with the default steps. Random chunks and position never beat middle truncation with an uncorrected interval that excludes zero, while at each default window every policy that ranks by the question does, except dense ranking on LongBench-v2 (Tables~\ref{tab:main}, \ref{tab:windows} and~\ref{tab:other}). Every policy at a window sends about the same number of tokens. What separates them is thus the text they keep, not the shorter context to which \citet{gao2026ink} trace most of the benefit of filtering. The \recipe{} is significantly better than position at every window on MRCR and at 32K and 64K on AA-LCR. The difference is not significant at 80K on AA-LCR, where more of each prompt fits, or at any window on LongBench-v2, where there is little to recover (Table~\ref{tab:primary}). 

Position, however, lacks the recipe's steps, and on AA-LCR, whose answers can draw on several documents, the steps help even without the question. With 7,500-token chunks, position runs out of budget before the later documents (Figure~\ref{fig:spans}). At 32K, it leaves at least one document out for 86 of the 100 questions. The position recipe takes the steps but still ranks by position. It keeps text from nearly every document and gains 21 points over middle truncation at 32K. Ranking by the question still adds to the same steps, more consistently with fusion than with BM25 (Table~\ref{tab:windows}). Across benchmarks, neither ranking dominates, and the BM25 recipe needs no embedding model (see the appendix).

\paragraph{RQ3: On MRCR, the recipe falls short of the oracle only where it misses the target.} Its shortfall is one of retrieval, not of reading. Under the four policies of Table~\ref{tab:visibility}, no prompt with an incomplete target turn gets an exact match, as expected, since the model must copy the target exactly. The informative factor is therefore the reading factor: where the \recipe{} keeps the target complete, the model reads its prompt as well as the oracle's on the same questions, never more than one answer behind, whether or not the prompt keeps the other needle turns (Table~\ref{tab:needles}, in the appendix). Evidence recall thus sets how much the recipe recovers. At 32K, it keeps the target complete in 48\% of prompts and recovers 43\% of the oracle's gain over middle truncation, and both rise to 100\% at 262K. The BM25 recipe has higher evidence recall, as lexical matching suits needle requests that repeat the description almost word for word, and so recovers more at every window below 262K. Evidence recall also explains why middle truncation loses less as the window grows. It keeps the target complete in 9\% of prompts at 32K and 62\% at 262K. The oracle is not an upper bound. Dropping the other needle turns changes the task (Table~\ref{tab:needles}), and when the needles are guaranteed, less context helps, as input length alone degrades performance \cite{levy2024same}. The oracle scores 75.0\% at 32K against 61.7\% at 262K (Table~\ref{tab:windows}).

\paragraph{RQ4: The recipe still leads with thinking and for a second model, and middle truncation understates what thinking adds.} The \recipe{} leads middle truncation at every window in all four configurations (Figure~\ref{fig:extension}). In every configuration, it recovers at least three quarters of what middle truncation loses against full context on AA-LCR, and more than half of what middle truncation loses against the oracle on MRCR at 64K and 128K. These shares are exploratory. The lead is significant at every window on MRCR (32K--128K) and at 32K on AA-LCR in all four configurations, after Holm's correction within each. On LongBench-v2, it is significant at one window at most (Table~\ref{tab:extension}, in the appendix). DeepSeek without thinking scores only 42\% on AA-LCR even with full context, against 80\% with thinking, so it has less to lose at 64K and 80K, where middle truncation scores 9 and 6 points below full context (see the appendix). The recipe also leads position on AA-LCR at 64K in all four configurations, and significantly so for Qwen3.6.

Middle truncation also understates what thinking adds. In an exploratory comparison, the recipe's lead over middle truncation grows with thinking at 12 of the 18 pairs of model and window and barely changes at the other six (see the appendix); equivalently, thinking gains more under the recipe than under middle truncation. On MRCR at 64K, thinking changes middle truncation's score by $-$1.7 points for Qwen3.6 and 0.0 for DeepSeek, but raises the recipe's by 9.2 and 15.0. An evaluation that compared thinking on and off under middle truncation would conclude that it does not help on MRCR at this window. MRCR shows why. Thinking leaves the evidence unchanged, and under the policies of Table~\ref{tab:visibility}, no prompt with an incomplete target turn gets an exact match in any configuration. At 64K, middle truncation keeps the target complete in only 21 of Qwen3.6's 120 prompts, and the model already answers 18 of them without thinking. Thinking mostly raises exact match on the prompts that keep the target complete, and the recipe keeps it complete far more often than middle truncation. Thinking thus helps the model use the evidence a prompt keeps, but cannot make up for evidence the prompt lacks.

\section{Limitations}
\paragraph{Samples.} Every run with thinking, and every DeepSeek run, is one sample, and AA-LCR's repeated runs differ by up to 6 points; thinking also switches decoding from greedy to sampled. Each benchmark has 100 to 221 questions (Table~\ref{tab:benchmarks}).

\paragraph{Benchmarks.} On AA-LCR and LongBench-v2, we impose the window on a model that reads 262K, and a model built for 64K may use it differently. Our LongBench-v2 questions leave out the prompts over 262K, which overflow without an imposed window. The oracle and evidence recall need the evidence's location, so their account of why query-aware truncation falls short rests on MRCR alone.

\paragraph{Design choices.} Pilots shape some of our choices: one on AA-LCR motivates the floor, and we change MRCR's release, query and default chunk size after an eight-needle pilot on which dense retrieval ties truncation. We design the position and BM25 recipes, and choose the test for the primary comparisons, after the \recipe's results are known. Adding the recipe's steps one at a time cannot show which step helps most, and we do not test a cross-encoder reranker or prompt compression \cite{jiang2024longllmlingua}. Such policies could only raise the lower bound that the recipe sets on how much of middle truncation's loss is avoidable.

\paragraph{Grading.} AA-LCR scores depend on an LLM grader, which we check by hand only for Qwen3.6 without thinking: its accuracy has a 95\% lower bound of 84.9\%, and it grades 3 of 276 recurring answers inconsistently. Scores also depend on a 4,096-token answer cap, which answers reach more often under middle truncation than under the recipe, and never under full context.

\section{Conclusion}
In line with \citet{arjmandi2026distractor}, long-context evaluations that cut out the middle of overflowing prompts measure their overflow policy as well as the model. Comparing policies at the same token budget, rather than with a full input, shows how much this costs. Query-aware truncation recovers most of what middle truncation loses on AA-LCR and MRCR, and ranking by the question recovers more than ranking that ignores it. The gain holds for a second, larger model and with thinking enabled. On MRCR, where we can locate the evidence, the recipe falls short of the oracle only where its prompt misses part of the evidence.

A truncated score thus mixes the model with its overflow policy: on AA-LCR at 32K, the same model scores 21\% under middle truncation, 58\% under the \recipe{} and 65\% with full context. Comparisons between configurations suffer too, because no configuration can use evidence that the cut removed: in an exploratory comparison, middle truncation hides what thinking adds on MRCR at 64K. Evaluations that must truncate should therefore report their overflow policy, how much of each prompt it keeps and, where the evidence is marked, its evidence recall, alongside their scores. Systems that must fit their input to a token budget face the same choice, and our results suggest choosing the text by the question rather than by position. Future work should test more model families and sizes, and extend the oracle and evidence recall to benchmarks of real documents that mark where the evidence is.

\section{AI Usage Statement}
We used an AI assistant, Claude (Anthropic), to help write the experiment and analysis code and to draft and edit the text of this paper. The authors designed the study, reviewed all of the assistant's work, and take full responsibility for the paper's content.

\bibliography{references}

\appendix
\section{Appendix: Conditions, Serving and Grading}
\begin{figure}[tp]
\centering
\includegraphics[width=\columnwidth]{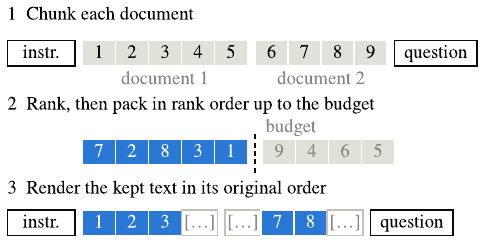}
\caption{How selection builds a prompt: (1) each document is split into overlapping chunks; (2) a ranking, which may or may not use the question, orders all chunks, and packing keeps them in rank order until the budget is spent; (3) the kept text is rendered in its original order, with an omission marker wherever text is dropped.}
\label{fig:pipeline}
\end{figure}

\paragraph{Conditions.} With Qwen3.6 and thinking disabled, we run most policies of Table~\ref{tab:policies} at every window: 32K, 64K and 80K on AA-LCR, whose prompts all fit at 128K; 32K, 64K, 128K and 262K on MRCR; and 32K, 64K and 128K on LongBench-v2. Random chunks runs three seeds at each default window, and full context runs once, at 262K. The oracle runs on MRCR only, the one benchmark whose evidence we can locate, and the position recipe on AA-LCR only, because on a prompt that holds one text, position is in effect middle truncation with an omission marker. All four configurations run the 29 conditions of Table~\ref{tab:extension-scores}: middle truncation and the \recipe{} at 32K, 64K and 80K on AA-LCR and at 32K, 64K and 128K on the others, as 128K is the largest MRCR window that leaves Qwen3.6 room to think; MRCR's oracle at 64K and 128K; position and the position recipe on AA-LCR, and the BM25 recipe on each benchmark, at one window; and, on AA-LCR and LongBench-v2, full context and no context.

\paragraph{Prompts.} We use AA-LCR's official prompt and MRCR v2's released prompts. On LongBench-v2, a system prompt asks for a single letter, and we constrain decoding to A--D. We reserve 4,096 tokens for the answer on AA-LCR and MRCR and 8 on LongBench-v2.

\paragraph{Serving nodes.} Every reported Qwen3.6 run is served by one of two nodes with the same GPUs, on which greedy decoding is repeatable: at each default window, the recipe and a separate run of the ablation's last configuration build the same prompts and give the same answers to all 120 MRCR questions on different nodes, and to all 221 LongBench-v2 questions thirteen days apart. A third node, which first served the \recipe's runs and the BM25 runs at windows other than the default, answers identical prompts differently. Under a rule fixed before the reruns, we rerun those 17 runs on one of the two nodes, whatever their results, and report only the reruns. The third node's scores differ from the reruns' by up to 6 points, 1.5 on average; the largest gap is the \recipe{} on AA-LCR at 64K, 58\% there against the 64\% we report. With the third node's runs, 12 rather than 13 of the 20 primary comparisons would be significant: on AA-LCR at 64K, the recipe would lead position by 12.0 points [+1.0, +23.8] (Holm-corrected $p = 0.38$), lead the BM25 and position recipes by only 5.0 [$-$3.8, +14.6] and 6.0 [$-$4.0, +16.5], and differ from full context by $-$7.0 [$-$14.3, +1.0]. Every comparison with middle truncation would keep its result.

\paragraph{Grader check.} Luna grades every AA-LCR answer we report; we call it through OpenRouter as \texttt{openai/\allowbreak gpt-5.6-luna}, and all our calls fall between 8 November and 5 December 2026. The served model, Qwen3.6-35B-A3B, grades the same answers as a check; since it is also the model under test, hand labels settle each disagreement. Without seeing either grade, we label by hand all 42 of the 3,100 answers of the 31 AA-LCR runs with context on which the two graders disagree, mixed with 46 randomly drawn agreements (Table~\ref{tab:grader}); on the no-context run, the graders agree on every answer. Luna's 15 errors change no run's accuracy by more than two points, but they are only the errors we find: both graders are wrong on 2 of the 46 sampled agreements, which extrapolates to about 130 of the 3,058 agreements, about 4 per run. Graded by Qwen3.6 instead, every run's accuracy stays within 4 points of Luna's, 1.2 on average. For the three other configurations, which we do not label by hand, each model's own grades agree with Luna's on 94 to 100\% of each run's answers. Of the 276 answers that recur verbatim in more than one run, Luna grades 3 differently from one run to another.

\begin{table}[tp]
\centering
\small
\setlength{\tabcolsep}{4pt}
\begin{tabular}{lrrcc}
\toprule
 & & & \multicolumn{2}{c}{Right} \\
\cmidrule(lr){4-5}
Graders & Answers & Labeled & Luna & Qwen3.6 \\
\midrule
Disagree & 42 & 42 & 29 & 13 \\
Agree & 3,058 & 46 & 44 & 44 \\
\midrule
\multicolumn{3}{l}{Estimated accuracy (\%)} & 95.3 & 94.8 \\
\multicolumn{3}{l}{95\% interval} & [84.9, 99.1] & [84.4, 98.5] \\
\bottomrule
\end{tabular}

\caption{Grader check on the 3,100 answers of the 31 AA-LCR runs with context, with Qwen3.6 without thinking. A grader's accuracy counts the disagreements it gets right and assumes that the sampled share of right agreements, 44 of 46, holds for all 3,058 agreements; the interval is the Clopper--Pearson interval \cite{clopper1934binomial} of that share.}
\label{tab:grader}
\end{table}

\paragraph{Answer length.} With thinking disabled, the model often works through an AA-LCR problem in its answer, and the judge grades the value the answer finally commits to. Of the 144 AA-LCR answers that reach the 4,096-token cap, Luna marks 136 as incorrect. At 64K, middle truncation reaches it on 5 answers, the \recipe{} on 2 and full context on none (Table~\ref{tab:cost}). Leaving out the questions on which either reaches it, the recipe still leads middle truncation by 40, 24 and 14 points at 32K, 64K and 80K, with intervals that exclude zero.

\paragraph{MRCR's released score.} The benchmark's released score runs about 1 to 4 points above exact match for every policy in the main text and never reverses their order, except for DeepSeek with thinking, whose near-exact copies (see the MRCR paragraph of the thinking appendix) put it up to 13 points higher and reverse the oracle and the BM25 recipe at 128K.

\section{Appendix: Additional Results}
Every table and figure in this section shows Qwen3.6 without thinking.

\begin{table*}[tp]
\centering
\small
\begin{tabular}{l lrr lrr}
\toprule
 & \multicolumn{3}{c}{Against middle truncation} & \multicolumn{3}{c}{Against position} \\
\cmidrule(lr){2-4} \cmidrule(lr){5-7}
Window & $\Delta$ [95\% CI] & $p$ & Holm $p$ & $\Delta$ [95\% CI] & $p$ & Holm $p$ \\
\midrule
\multicolumn{7}{l}{\emph{AA-LCR}} \\
32K & +37.0 [+24.7, +48.3] & $<$0.001 & \textbf{$<$0.001} & +31.0 [+21.2, +40.8] & $<$0.001 & \textbf{$<$0.001} \\
64K & +24.0 [+14.3, +35.0] & $<$0.001 & \textbf{$<$0.001} & +18.0 [+9.1, +28.7] & 0.001 & \textbf{0.010} \\
80K & +17.0 [+7.7, +27.3] & 0.004 & \textbf{0.031} & +11.0 [+3.4, +20.4] & 0.016 & 0.114 \\
\midrule
\multicolumn{7}{l}{\emph{MRCR v2}} \\
32K & +29.2 [+20.8, +37.5] & $<$0.001 & \textbf{$<$0.001} & +29.2 [+20.8, +37.5] & $<$0.001 & \textbf{$<$0.001} \\
64K & +28.3 [+18.3, +38.3] & $<$0.001 & \textbf{$<$0.001} & +30.0 [+20.0, +40.0] & $<$0.001 & \textbf{$<$0.001} \\
128K & +29.2 [+20.0, +37.5] & $<$0.001 & \textbf{$<$0.001} & +29.2 [+20.0, +37.5] & $<$0.001 & \textbf{$<$0.001} \\
262K & +23.3 [+15.0, +30.8] & $<$0.001 & \textbf{$<$0.001} & +23.3 [+15.0, +31.7] & $<$0.001 & \textbf{$<$0.001} \\
\midrule
\multicolumn{7}{l}{\emph{LongBench-v2}} \\
32K & +7.2 [+0.5, +14.2] & 0.044 & 0.226 & +5.0 [$-$2.3, +12.3] & 0.223 & 0.668 \\
64K & +6.3 [+0.9, +12.0] & 0.038 & 0.226 & +4.5 [$-$0.9, +10.0] & 0.144 & 0.576 \\
128K & +1.8 [$-$0.5, +4.5] & 0.290 & 0.668 & +1.4 [$-$0.9, +3.8] & 0.454 & 0.668 \\
\bottomrule
\end{tabular}

\caption{The 20 primary comparisons: the \recipe{} against middle truncation and against position, at every window. $\Delta$ is the paired difference in points, with its 95\% bootstrap interval. $p$ is from a two-sided paired randomization test with 100,000 swaps of the two policies' outcomes, by document set on AA-LCR, by text on LongBench-v2 and by question within each conversation on MRCR. Holm $p$ is corrected across all 20 comparisons; bold marks the significant ones ($< 0.05$). On MRCR and LongBench-v2, the second comparison largely repeats the first, which only makes the correction stricter.}
\label{tab:primary}
\end{table*}

\begin{table*}[tp]
\centering
\small
\setlength{\tabcolsep}{4pt}
\begin{tabular}{lcccc}
\toprule
\emph{AA-LCR} & 32K & 64K & 80K &  \\
\midrule
Middle truncation & 21.0 & 40.0 & 45.0 &  \\
Position & 27.0 & 46.0 & 51.0 &  \\
Position recipe & 42.0 & 52.0 & 53.0 &  \\
BM25 & 36.0 & 54.0 & 52.0 &  \\
BM25 recipe & 49.0 & 53.0 & 64.0 &  \\
Fusion recipe & 58.0 & 64.0 & 62.0 &  \\
Full context (262K) & \multicolumn{3}{c}{65.0} &  \\
\addlinespace
Position $-$ middle truncation & +6.0 [$-$2.4, +14.3] & +6.0 [$-$4.6, +16.5] & +6.0 [$-$4.4, +15.6] &  \\
Position recipe $-$ middle truncation & +21.0 [+8.4, +32.7] & +12.0 [0.0, +22.7] & +8.0 [$-$5.2, +19.2] &  \\
Middle truncation $-$ full context & $-$44.0 [$-$56.8, $-$31.0] & $-$25.0 [$-$35.2, $-$15.1] & $-$20.0 [$-$29.1, $-$10.4] &  \\
BM25 recipe $-$ full context & $-$16.0 [$-$26.7, $-$3.7] & $-$12.0 [$-$19.2, $-$4.3] & $-$1.0 [$-$7.2, +5.0] &  \\
Fusion recipe $-$ full context & $-$7.0 [$-$16.7, +2.0] & $-$1.0 [$-$8.7, +8.0] & $-$3.0 [$-$9.4, +4.1] &  \\
BM25 recipe $-$ BM25 & +13.0 [+1.1, +26.6] & $-$1.0 [$-$10.3, +10.9] & +12.0 [+2.9, +20.9] &  \\
Fusion recipe $-$ BM25 recipe & +9.0 [$-$3.2, +21.2] & +11.0 [+5.0, +17.8] & $-$2.0 [$-$6.7, +3.5] &  \\
Fusion recipe $-$ position recipe & +16.0 [+7.2, +24.2] & +12.0 [+2.9, +23.0] & +9.0 [$-$0.8, +20.8] &  \\
BM25 recipe $-$ position recipe & +7.0 [$-$6.2, +21.1] & +1.0 [$-$7.3, +10.7] & +11.0 [+3.4, +20.0] &  \\
Fusion recipe $-$ without the floor & +2.0 [$-$3.7, +8.9] & +1.0 [$-$3.4, +5.7] & 0.0 [0.0, 0.0] &  \\
\midrule
\emph{MRCR v2} & 32K & 64K & 128K & 262K \\
\midrule
Middle truncation & 7.5 & 15.0 & 26.7 & 38.3 \\
Position & 7.5 & 13.3 & 26.7 & 38.3 \\
BM25 & 25.0 & 36.7 & 47.5 & 60.0 \\
BM25 recipe & 45.8 & 55.0 & 57.5 & 57.5 \\
Fusion recipe & 36.7 & 43.3 & 55.8 & 61.7 \\
Oracle & 75.0 & 63.3 & 59.2 & 61.7 \\
\addlinespace
Position $-$ middle truncation & 0.0 [0.0, 0.0] & $-$1.7 [$-$4.2, 0.0] & 0.0 [$-$2.5, +2.5] & 0.0 [$-$2.5, +2.5] \\
BM25 recipe $-$ BM25 & +20.8 [+11.7, +30.0] & +18.3 [+8.3, +28.3] & +10.0 [+1.7, +18.3] & $-$2.5 [$-$9.2, +3.3] \\
Fusion recipe $-$ BM25 recipe & $-$9.2 [$-$20.0, +1.7] & $-$11.7 [$-$20.8, $-$2.5] & $-$1.7 [$-$9.2, +5.8] & +4.2 [0.0, +9.2] \\
Oracle $-$ fusion recipe & +38.3 [+27.5, +49.2] & +20.0 [+11.7, +28.3] & +3.3 [$-$3.3, +10.0] & 0.0 [$-$2.5, +2.5] \\
Oracle $-$ oracle at 262K & +13.3 [+4.2, +22.5] &  &  &  \\
Dense, full-question query $-$ dense &  &  &  & $-$9.2 [$-$15.0, $-$4.2] \\
Dense, 7,500-token chunks $-$ dense &  &  &  & $-$10.0 [$-$17.5, $-$2.5] \\
\midrule
\emph{LongBench-v2} & 32K & 64K & 128K &  \\
\midrule
Middle truncation & 38.9 & 40.7 & 44.8 &  \\
Position & 41.2 & 42.5 & 45.2 &  \\
BM25 & 45.7 & 48.9 & 46.2 &  \\
BM25 recipe & 48.0 & 49.8 & 47.5 &  \\
Fusion recipe & 46.2 & 47.1 & 46.6 &  \\
Full context (262K) & \multicolumn{3}{c}{46.6} &  \\
\addlinespace
Position $-$ middle truncation & +2.3 [$-$1.7, +6.4] & +1.8 [$-$1.8, +5.6] & +0.5 [$-$0.9, +2.1] &  \\
Middle truncation $-$ full context & $-$7.7 [$-$14.9, $-$0.9] & $-$5.9 [$-$11.4, $-$0.9] & $-$1.8 [$-$4.5, +0.5] &  \\
BM25 recipe $-$ full context & +1.4 [$-$3.6, +6.3] & +3.2 [$-$1.8, +7.8] & +0.9 [$-$1.9, +3.8] &  \\
Fusion recipe $-$ full context & $-$0.5 [$-$5.4, +4.7] & +0.5 [$-$4.0, +4.8] & 0.0 [$-$2.6, +2.5] &  \\
BM25 recipe $-$ BM25 & +2.3 [$-$2.9, +7.5] & +0.9 [$-$3.7, +5.5] & +1.4 [$-$1.3, +4.1] &  \\
Fusion recipe $-$ BM25 recipe & $-$1.8 [$-$6.0, +2.3] & $-$2.7 [$-$6.8, +1.3] & $-$0.9 [$-$3.2, +1.3] &  \\
\bottomrule
\end{tabular}

\caption{Scores and paired differences at every window. Scores are accuracy on AA-LCR and LongBench-v2 and exact match on MRCR, in percent; each difference is in points, with its 95\% bootstrap interval. Full context is the 262K run. The floor is compared on AA-LCR only, because it cannot change a prompt that holds one text, and the oracle with its own 262K run at 32K only.}
\label{tab:windows}
\end{table*}

\begin{figure}[tp]
\centering
\includegraphics[width=\columnwidth]{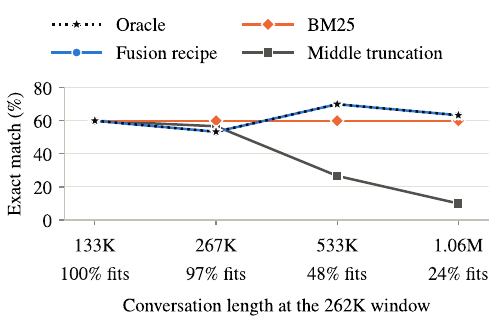}
\caption{MRCR exact match by conversation length at the 262K window, with Qwen3.6 without thinking, 30 questions per conversation. Under each length is the share of the conversation that fits the budget. The 133K conversation fits and 97\% of the 267K one does, so the recipe's gain over middle truncation comes from the two longest conversations, 60 of the 120 questions. Position matches middle truncation on every conversation and is not shown. The \recipe{} matches the oracle on every conversation, so the two lines coincide.}
\label{fig:mrcr-length}
\end{figure}

\paragraph{Other policies.} Table~\ref{tab:other} gives the policies that the main text does not report. \emph{Marked middle truncation} makes the same cut as middle truncation but inserts an omission marker there, to test whether knowing that text is missing helps the model. \emph{Head only} keeps only the start of the documents, followed by the whole question. On MRCR, each prompt is one user message that holds the conversation and the question, so truncation cuts inside the conversation. Dense and fusion ranking take the default chunking and packing, like BM25, and each scores within 5 points of BM25 on every benchmark. On MRCR, querying with the full question, or using the 7,500-token chunks of the other benchmarks, costs dense about 10 points (Table~\ref{tab:windows}).

\begin{table*}[tp]
\centering
\small
\begin{tabular}{l rl rl rl}
\toprule
 & \multicolumn{2}{c}{AA-LCR, 64K} & \multicolumn{2}{c}{MRCR v2, 262K} & \multicolumn{2}{c}{LongBench-v2, 64K} \\
\cmidrule(lr){2-3} \cmidrule(lr){4-5} \cmidrule(lr){6-7}
Policy & Acc. & $\Delta$ [95\% CI] & EM & $\Delta$ [95\% CI] & Acc. & $\Delta$ [95\% CI] \\
\midrule
Middle truncation & 40.0 &  & 38.3 &  & 40.7 &  \\
\midrule
Marked middle truncation & 40.0 & 0.0 [$-$5.1, +4.5] & 38.3 & 0.0 [0.0, 0.0] & 40.3 & $-$0.5 [$-$3.2, +2.2] \\
Head only & 42.0 & +2.0 [$-$7.1, +11.2] & 38.3 & 0.0 [$-$5.0, +5.0] & 40.3 & $-$0.5 [$-$6.0, +5.1] \\
\midrule
Random chunks, seed 0 & 35.0 & $-$5.0 [$-$15.7, +6.0] & 41.7 & +3.3 [$-$4.2, +10.8] & 41.2 & +0.5 [$-$6.1, +6.9] \\
Random chunks, seed 1 & 33.0 & $-$7.0 [$-$17.2, +3.2] & 37.5 & $-$0.8 [$-$7.5, +5.8] & 39.8 & $-$0.9 [$-$7.7, +5.7] \\
Random chunks, seed 2 & 32.0 & $-$8.0 [$-$17.9, +1.0] & 37.5 & $-$0.8 [$-$9.2, +7.5] & 46.6 & +5.9 [0.0, +11.9] \\
\midrule
Dense & 56.0 & +16.0 [+8.0, +25.3] & 55.0 & +16.7 [+9.2, +24.2] & 45.7 & +5.0 [$-$1.6, +11.7] \\
Fusion & 53.0 & +13.0 [+4.5, +22.2] & 55.8 & +17.5 [+10.0, +25.0] & 48.4 & +7.7 [+2.7, +12.9] \\
\bottomrule
\end{tabular}

\caption{The policies at each benchmark's default window that the main text does not report, with middle truncation for reference. Acc.\ and EM are percentages; $\Delta$ is the paired difference from middle truncation in points, with its 95\% bootstrap interval.}
\label{tab:other}
\end{table*}

\paragraph{The recipe's steps.} Table~\ref{tab:ladder} adds the \recipe's steps to fusion one at a time. Our plan fixes this ablation on MRCR and LongBench-v2; on AA-LCR, we run it after the recipe is fixed. Only one step has an interval that excludes zero, the neighboring chunks on AA-LCR, but as the plan requires, we keep every step whatever its effect. The floor cannot change a prompt that holds one text.

\paragraph{BM25 and fusion ranking.} With the recipe's steps, neither ranking dominates. BM25 leads fusion at 7 of the 10 windows, but only two differences have intervals that exclude zero, one in each direction: fusion leads on AA-LCR at 64K by 11 points, and BM25 leads on MRCR at 64K by 12 (Table~\ref{tab:windows}). Against the position recipe on AA-LCR, fusion ranking adds 9 to 16 points, with intervals that exclude zero at two of the three windows, and BM25 ranking adds 1 to 11, with an interval that excludes zero only at 80K. We keep the \recipe{} as the primary configuration because we design the BM25 recipe after the recipe's results are known. The BM25 recipe needs no embedding model, so it is the cheaper of the two (Table~\ref{tab:cost}).

\begin{table*}[tp]
\centering
\small
\begin{tabular}{l rl rl rl}
\toprule
 & \multicolumn{2}{c}{AA-LCR, 64K} & \multicolumn{2}{c}{MRCR v2, 262K} & \multicolumn{2}{c}{LongBench-v2, 64K} \\
\cmidrule(lr){2-3} \cmidrule(lr){4-5} \cmidrule(lr){6-7}
Configuration & Acc. & $\Delta$ [95\% CI] & EM & $\Delta$ [95\% CI] & Acc. & $\Delta$ [95\% CI] \\
\midrule
Fusion & 53.0 &  & 55.8 &  & 48.4 &  \\
+ 1,024-token chunks & 56.0 & +3.0 [$-$8.1, +14.3] & 56.7 & +0.8 [$-$5.8, +7.5] & 49.8 & +1.4 [$-$2.7, +5.5] \\
+ neighboring chunks & 67.0 & +11.0 [+3.5, +18.1] & 61.7 & +5.0 [$-$1.7, +11.7] & 46.2 & $-$3.6 [$-$7.7, +0.4] \\
+ fill packing & 63.0 & $-$4.0 [$-$12.1, +5.7] & 61.7 & 0.0 [$-$3.3, +3.3] & 47.1 & +0.9 [$-$1.3, +3.1] \\
+ document floor & 64.0 & +1.0 [$-$3.4, +5.7] & 61.7 & 0.0 [0.0, 0.0] & 47.1 & 0.0 [0.0, 0.0] \\
\bottomrule
\end{tabular}

\caption{The cumulative ablation at each benchmark's default window. Each row adds one of the \recipe's steps to the row above, and the last row is the recipe. $\Delta$ is the paired difference from the row above in points, with its 95\% bootstrap interval.}
\label{tab:ladder}
\end{table*}

\paragraph{MRCR needle turns.} Dropping needle turns changes the task, so the oracle is not an upper bound (Table~\ref{tab:needles}): at 32K, the recipe's lead over the oracle on the questions whose target turn it keeps complete, 44 answers against 39, comes from prompts that keep fewer than four needle turns. With all four, the two agree to within two answers at every window; with fewer, the recipe answers more than the oracle at 32K and 128K and fewer at 64K, so dropping needle turns does not help consistently.

\begin{table*}[tp]
\centering
\small
\begin{tabular}{l rrrr rrrr rrrr}
\toprule
 & \multicolumn{4}{c}{32K window} & \multicolumn{4}{c}{64K window} & \multicolumn{4}{c}{128K window} \\
\cmidrule(lr){2-5} \cmidrule(lr){6-9} \cmidrule(lr){10-13}
Needle turns complete & 1 & 2 & 3 & 4 & 1 & 2 & 3 & 4 & 1 & 2 & 3 & 4 \\
\midrule
Questions & 9 & 9 & 28 & 11 & 2 & 13 & 21 & 49 & --- & 1 & 14 & 92 \\
Fusion recipe & 7 & 8 & 21 & 8 & 2 & 9 & 13 & 28 & --- & 1 & 12 & 54 \\
Oracle & 6 & 7 & 18 & 8 & 1 & 9 & 16 & 27 & --- & 0 & 11 & 52 \\
\bottomrule
\end{tabular}

\caption{MRCR questions whose target turn the \recipe{} keeps complete, by how many of the four needle turns the prompt keeps complete: the number of questions, the recipe's exact matches and the oracle's on the same questions. At 262K, 119 of the 120 prompts keep all four.}
\label{tab:needles}
\end{table*}

\section{Appendix: Thinking and a Second Model}
\paragraph{Setup.} Qwen3.6 with thinking runs on the same two nodes and server as without it. We serve DeepSeek with vLLM 0.26.0 on one node of four NVIDIA H200 GPUs; within each configuration, all runs of a benchmark share one node. We use the 0731 release of DeepSeek-V4-Flash, which supersedes its preview. vLLM 0.26.0 predates that release and names the effort levels as the preview does, so we request its \texttt{max} level, which writes the instruction that the 0731 release gives its high level. With thinking, Qwen3.6 samples with its card's thinking settings for precise coding tasks (temperature 0.6, top-$p$ 0.95 and top-$k$ 20), and DeepSeek at the temperature 1.0 and top-$p$ 1.0 that its card recommends, with a seed derived from each question. Without thinking, DeepSeek decodes greedily, yet each repeat of an AA-LCR condition reproduces the first run's answer character for character on only 8 to 11 of the 100 questions. Pilots on 52 of the questions, under rules fixed before we read the deciding pilot, set the allowance and DeepSeek's effort level; no pilot answer of either model exceeds 81,920 tokens, against the 393,216 that DeepSeek's card recommends at high effort. In the full runs, 74 of Qwen3.6's 4,569 answers with thinking reach the allowance, 70 of them repeating a passage, and 16 of DeepSeek's. Middle truncation draws 24 of Qwen3.6's 26 on AA-LCR and MRCR, while DeepSeek's are spread across policies.

\begin{table*}[tp]
\centering
\small
\begin{tabular}{l llll}
\toprule
 & \multicolumn{2}{c}{Qwen3.6-35B-A3B} & \multicolumn{2}{c}{DeepSeek-V4-Flash-0731} \\
\cmidrule(lr){2-3} \cmidrule(lr){4-5}
Window & Thinking off & Thinking on & Thinking off & Thinking on \\
\midrule
\multicolumn{5}{l}{\emph{AA-LCR}} \\
32K & \textbf{+37.0} [+24.7, +48.3] & \textbf{+39.0} [+26.7, +51.5] & \textbf{+22.0} [+12.2, +31.5] & \textbf{+45.0} [+32.3, +56.9] \\
64K & \textbf{+24.0} [+14.3, +35.0] & \textbf{+28.0} [+15.7, +39.4] & +10.0 [0.0, +20.9] & \textbf{+24.0} [+14.5, +34.0] \\
80K & \textbf{+17.0} [+7.7, +27.3] & \textbf{+23.0} [+13.9, +33.3] & +5.0 [$-$4.9, +15.0] & +15.0 [+4.9, +25.3] \\
64K, position & \textbf{+18.0} [+9.1, +28.7] & \textbf{+16.0} [+7.7, +24.2] & +9.0 [0.0, +19.3] & +16.0 [+5.0, +26.7] \\
\midrule
\multicolumn{5}{l}{\emph{MRCR v2}} \\
32K & \textbf{+29.2} [+20.8, +37.5] & \textbf{+30.8} [+21.7, +40.0] & \textbf{+15.0} [+6.7, +23.3] & \textbf{+20.8} [+12.5, +29.2] \\
64K & \textbf{+28.3} [+18.3, +38.3] & \textbf{+39.2} [+29.2, +49.2] & \textbf{+19.2} [+10.0, +28.3] & \textbf{+34.2} [+23.3, +44.2] \\
128K & \textbf{+29.2} [+20.0, +37.5] & \textbf{+33.3} [+24.2, +42.5] & \textbf{+12.5} [+5.0, +20.8] & \textbf{+28.3} [+17.5, +39.2] \\
\midrule
\multicolumn{5}{l}{\emph{LongBench-v2}} \\
32K & +7.2 [+0.5, +14.2] & +6.3 [$-$0.9, +13.8] & +4.1 [$-$2.7, +11.1] & \textbf{+18.1} [+11.7, +24.5] \\
64K & +6.3 [+0.9, +12.0] & \textbf{+12.2} [+5.6, +19.0] & +5.9 [0.0, +11.5] & +5.4 [$-$0.5, +11.5] \\
128K & +1.8 [$-$0.5, +4.5] & +0.5 [$-$3.7, +4.8] & +4.1 [0.0, +8.3] & +3.2 [$-$1.7, +8.0] \\
\bottomrule
\end{tabular}

\caption{The ten primary comparisons of each configuration: the \recipe{} against middle truncation at every window that all four configurations run, and against position on AA-LCR at 64K. Each cell is the paired difference in points, with its 95\% bootstrap interval; bold marks a randomization-test $p$-value, as in Table~\ref{tab:primary}, below 0.05 after Holm's correction within the configuration. For Qwen3.6 without thinking these are 10 of the 20 comparisons of Table~\ref{tab:primary}, corrected here as a family of ten; the same ones are significant either way.}
\label{tab:extension}
\end{table*}

\begin{table*}[tp]
\centering
\small
\begin{minipage}{\columnwidth}
\centering
\begin{tabular}{ll rrrr}
\toprule
 & & \multicolumn{2}{c}{Qwen3.6} & \multicolumn{2}{c}{DeepSeek} \\
\cmidrule(lr){3-4} \cmidrule(lr){5-6}
Policy & Window & Off & On & Off & On \\
\midrule
\multicolumn{6}{l}{\emph{AA-LCR}} \\
Full context & 262K & 65.0 & 72.0 & 42.0 & 80.0 \\
No context & --- & 1.0 & 3.0 & 2.0 & 2.0 \\
Middle truncation & 32K & 21.0 & 21.0 & 17.0 & 30.0 \\
 & 64K & 40.0 & 38.0 & 33.0 & 54.0 \\
 & 80K & 45.0 & 50.0 & 36.0 & 62.0 \\
Fusion recipe & 32K & 58.0 & 60.0 & 39.0 & 75.0 \\
 & 64K & 64.0 & 66.0 & 43.0 & 78.0 \\
 & 80K & 62.0 & 73.0 & 41.0 & 77.0 \\
Position & 64K & 46.0 & 50.0 & 34.0 & 62.0 \\
Position recipe & 64K & 52.0 & 55.0 & 36.0 & 67.0 \\
BM25 recipe & 64K & 53.0 & 63.0 & 38.0 & 75.0 \\
\midrule
\multicolumn{6}{l}{\emph{MRCR v2}} \\
Middle truncation & 32K & 7.5 & 5.8 & 9.2 & 7.5 \\
 & 64K & 15.0 & 13.3 & 10.8 & 10.8 \\
 & 128K & 26.7 & 32.5 & 19.2 & 21.7 \\
Fusion recipe & 32K & 36.7 & 36.7 & 24.2 & 28.3 \\
 & 64K & 43.3 & 52.5 & 30.0 & 45.0 \\
 & 128K & 55.8 & 65.8 & 31.7 & 50.0 \\
BM25 recipe & 128K & 57.5 & 75.8 & 28.3 & 59.2 \\
Oracle & 64K & 63.3 & 85.0 & 33.3 & 66.7 \\
 & 128K & 59.2 & 76.7 & 35.8 & 56.7 \\
\midrule
\multicolumn{6}{l}{\emph{LongBench-v2}} \\
Full context & 262K & 46.6 & 59.7 & 44.3 & 64.3 \\
No context & --- & 32.1 & 29.4 & 33.0 & 42.1 \\
Middle truncation & 32K & 38.9 & 45.2 & 40.3 & 48.0 \\
 & 64K & 40.7 & 45.2 & 40.7 & 57.0 \\
 & 128K & 44.8 & 56.1 & 43.0 & 65.2 \\
Fusion recipe & 32K & 46.2 & 51.6 & 44.3 & 66.1 \\
 & 64K & 47.1 & 57.5 & 46.6 & 62.4 \\
 & 128K & 46.6 & 56.6 & 47.1 & 68.3 \\
BM25 recipe & 64K & 49.8 & 56.1 & 47.1 & 66.1 \\
\bottomrule
\end{tabular}

\caption{Scores of the 29 conditions in each configuration, in percent: accuracy on AA-LCR and LongBench-v2 and exact match on MRCR. Qwen3.6 is Qwen3.6-35B-A3B and DeepSeek is DeepSeek-V4-Flash-0731, each with thinking off and on. Full context is the 262K run; no context sends only the instructions and the question. AA-LCR's middle truncation and recipe at 64K are the first of three runs in the three configurations that repeat them.}
\label{tab:extension-scores}
\end{minipage}
\end{table*}

\paragraph{The lead with thinking.} With thinking, the recipe's lead over middle truncation grows by 4 to 23 points at 12 of the 18 pairs of model and window and changes by at most 2 points at the other six (Table~\ref{tab:extension}).

\paragraph{AA-LCR.} The three runs of middle truncation and of the \recipe{} at 64K differ by at most 6 points, and in all nine pairings of these runs, the recipe leads middle truncation by 24 to 34 points for Qwen3.6 with thinking, 7 to 12 for DeepSeek without thinking and 20 to 26 with it. Without thinking, DeepSeek misreads figures and slips in arithmetic: with full context, it answers 40 questions wrong that it answers right with thinking, and 2 the other way round. In the three other configurations, the position recipe leads position at 64K by 2 to 5 points, with intervals that include zero.

\paragraph{MRCR.} At 32K to 128K, the recipe keeps the target turn complete for 48 to 90\% of questions across the four configurations, against 9 to 43\% for middle truncation. Thinking raises exact match on the prompts that keep the target turn complete at 128K under every policy, by 11 to 19 points for Qwen3.6 and 6 to 31 for DeepSeek, and at 64K for the recipe and the oracle, but not for middle truncation at 32K and 64K, which keeps the target in few prompts. An exploratory exact match that ignores quote style and spaces at line ends, which the plan does not name, adds 47 exact matches across DeepSeek's nine MRCR runs with thinking and shrinks no lead of the recipe over middle truncation.

\paragraph{LongBench-v2.} With thinking, the texts add about twice as much over no context: 30.3 rather than 14.5 points for Qwen3.6, and 22.2 rather than 11.3 for DeepSeek. Middle truncation then loses more at 32K and 64K for both models (Table~\ref{tab:extension-scores}), as the account of LongBench-v2 in RQ1 implies: the more the model draws from the text, the more there is to lose.

\section{Appendix: Cost}
On AA-LCR and LongBench-v2, the model could read every prompt whole, so a smaller window there is a choice that saves input tokens. At 64K, the \recipe{} sends 58\% (AA-LCR) and 48\% (LongBench-v2) of full context's input tokens and scores within a point of it. The intervals include zero but are wide ($-$8.7 to +8.0 points on AA-LCR; Table~\ref{tab:windows}), and the third serving node moved this AA-LCR run more than any other, so we do not claim equivalence. Per question, BM25 adds 0.2 to 1.0\,s, the BM25 recipe 0.8 to 3.5\,s and the \recipe{}, embedding included, 1.4 to 3.7\,s (Table~\ref{tab:cost}); only on LongBench-v2, whose one-letter answers take 3.5\,s to generate, does the \recipe{} roughly double the time per question, to 7.2\,s. On AA-LCR, a question takes less time with the recipe (8.0\,s) than with middle truncation (8.2\,s): answers to middle-truncated prompts are 55\% longer than answers to the full prompt, while the recipe's are about as long. These counts ignore prefix caching: about three AA-LCR questions share each document set, and their full-context prompts share everything before the question, so a server that caches prefixes could prefill those documents once per set, while query-aware prompts differ from question to question. Thinking makes runs 4.3 times as long for Qwen3.6, 35\,s per question, and 8.6 times as long for DeepSeek, 55\,s per question on four H200 GPUs.

\begin{table*}[tp]
\centering
\small
\begin{tabular}{lrrrrrr}
\toprule
 & Input & Output & & Embedding & Select & Generate \\
Policy & (K tok.) & (tok.) & Capped & (s) & (s) & (s) \\
\midrule
\multicolumn{7}{l}{\emph{AA-LCR, 64K window}} \\
Full context & 106.6 & 522 & 0 & --- & --- & 9.7 \\
Middle truncation & 61.4 & 807 & 5 & --- & --- & 8.2 \\
BM25 & 58.3 & 855 & 6 & --- & 0.20 & 8.3 \\
Dense & 58.2 & 651 & 2 & 1.62 & 0.21 & 7.0 \\
BM25 recipe & 61.4 & 582 & 2 & --- & 0.79 & 6.8 \\
Fusion recipe & 61.4 & 549 & 2 & 0.64 & 0.76 & 6.6 \\
\midrule
\multicolumn{7}{l}{\emph{MRCR v2, 262K window}} \\
Middle truncation & 226.8 & 415 & 0 & --- & --- & 19.8 \\
BM25 & 225.4 & 398 & 0 & --- & 1.01 & 19.5 \\
Dense & 225.3 & 403 & 0 & 0.35 & 0.99 & 19.5 \\
BM25 recipe & 226.8 & 405 & 0 & --- & 3.48 & 19.6 \\
Fusion recipe & 226.8 & 402 & 0 & 0.27 & 3.32 & 19.6 \\
\midrule
\multicolumn{7}{l}{\emph{LongBench-v2, 64K window}} \\
Full context & 137.2 & --- & --- & --- & --- & 8.6 \\
Middle truncation & 65.5 & --- & --- & --- & --- & 3.5 \\
BM25 & 62.2 & --- & --- & --- & 0.22 & 3.3 \\
Dense & 62.2 & --- & --- & 4.49 & 0.23 & 3.3 \\
BM25 recipe & 65.5 & --- & --- & --- & 1.42 & 3.5 \\
Fusion recipe & 65.5 & --- & --- & 2.44 & 1.31 & 3.5 \\
\bottomrule
\end{tabular}

\caption{Input and output tokens and time per question at each benchmark's default window, with Qwen3.6 without thinking; full context is the 262K run. Output is the mean answer length in tokens; LongBench-v2's answers are a single letter. Capped is the number of answers that reach the 4,096-token cap. Embedding is the time to build the document index on one L40S GPU, spread over the questions that share a document set or conversation. Select is retrieval and packing; Generate is the model's generation time.}
\label{tab:cost}
\end{table*}


\end{document}